# Influence of the reduction temperature of $TiO_2$/rGO nanotubes on the structural defects studied by Raman spectroscopy

T.S. Pinheiro[1], W. Rondan[1], M.F. Malateaux[1], M. Lozada[1], I.Y. Abê[2], R. M. N. de Assunção[3], K.F. Albertin[4] and A. Champi[1*]

[1] Center of Natural and Human Sciences, Federal University of ABC, Santo André, SP 09210-580, Brazil
Laboratory of New Carbon Materials: Graphene.
[2]Universidade de São Paulo – Escola Politécnica, São Paulo-SP. Brazil.
[3]Universidade Federal de Uberlândia – Instituto de Ciências Exatas e Naturais do Pontal, Campus Pontal – Ituiutaba – MG, Brazil.
[4]Center of Engineering, Modelling and Applied Social Sciences, Federal University of ABC, Santo André, SP 09210-580, Brazil

* e-mail: ana.champi@ufabc.edu.br

## Abstract

Titanium oxide (TiO2) is an excellent photocatalyst, under ultraviolet light irradiation, for the degradation of various organic pollutants. However, $TiO_2$ is limited by its high band gap value (3.2 eV). To overcome this limitation, graphene oxide (GO) and its derivatives, with their high specific surface area and excellent light absorption properties, can enhance the efficiency of the photocatalytic properties of $TiO_2$ nanotubes. In this study, a material with potential use in photocatalysis was prepared by thermally incorporating GO into titanium oxide nanotubes ($TiO_2$NTs) using dip-coating deposition. The samples were characterized by Raman spectroscopy, field emission gun scanning electron microscopy (FEG-SEM), Fourier transform infrared spectroscopy (FTIR), Thermogravimetric analysis/differential scanning calorimetry/differential thermogravimetry (TGA/DSC/DTG) GA/DSC/DTG and UV-Vis spectroscopy. These techniques allowed for the observation of the effect of thermal treatment on the nanocomposite. It was determined that the optimum temperature for the thermal treatment of the $TiO_2$NTs/GO nanocomposite is 420 °C, evidenced by the analyzed Raman parameters (G-band, FWHM, $I_D/I_G$, distance between defects - $L_D$ and G-band position), which are consistent with a material that has few defects (increased $L_D$). Furthermore, the characterizations demonstrated the satisfactory formation of a reduction of functional groups for the formation of uniform $TiO_2$/rGO nanotubes, decrease in the edge defects of GO, tuning of the diameter $TiO_2$ and confirming the efficiency of the synthesis process of these nanostructures. Finally, the results are promising for potential applications in devices for photocatalysis and $CO_2$ storage.

**Keywords:** Titanium dioxide, Reduced graphene oxide, Nanotubes, Raman spectroscopy and electrochemical anodization.

## 1. Introduction

Titanium dioxide ($TiO_2$) is one of the most widely used semiconductors, renowned for its chemical stability, non-toxicity, biocompatibility, high efficiency, and cost-effectiveness [1-3]. Recently, the fabrication of $TiO_2$ with novel morphologies and enhanced properties has garnered significant attention. Among these morphologies, $TiO_2$ nanotube arrays ($TiO_2$NTs) have attracted particular interest due to their uniform tubular structures, which facilitate unidirectional electron transport and effective charge separation. Moreover, it is well-established that ordered $TiO_2$ nanotube arrays possess larger specific surface areas, rendering them ideal for photocatalytic applications [4,5]. This structure can be synthesized by several methods: electrochemical anodization, solvo-hydrothermal, sol-gel, template-assisted growth and chemical vapor deposition (CVD) [6-8]. Among these, the electrochemical anodization technique is attractive due to its low cost and its ability to promote self-organized and well-defined nanotubes. By precisely controlling the anodization parameters (like time and temperature), it is possible to control the shape, length, and diameter of the nanotubes [9].

One of the most important applications of $TiO_2$-based materials are their use as photocatalysts for the degradation of pollutants. Under UV light irradiation, which provides energy corresponding to its band gap of approximately 3.2 eV, $TiO_2$ undergoes excitation of electrons from the valence band to the conduction band, resulting in the formation of electron-hole pairs [10]. The holes can interact with adsorbed water molecules on the $TiO_2$ nanotube surfaces to generate hydroxyl radicals (OH), while the excited electrons can reduce dissolved oxygen to form superoxide radicals. These highly reactive species play a crucial role in the degradation of organic compounds, including odorant particles, viruses, and bacteria in the air [11].

However, the photocatalytic performance of $TiO_2$ is limited by its high band gap energy (3.2 eV) and its reliance on UV light, which constitutes only about 4–7% of the solar spectrum [12-13]. To enhance the photocatalytic efficiency of $TiO_2$, several strategies have been explored, including ionic doping [14], noble metals deposition [15], non-metal doping [16-18], and the incorporation of co-adsorbents into $TiO_2$ [19].

Graphene oxide (GO), a single-layer atomic material derived from graphite, consists of carbon, hydrogen and oxygen atoms. The high specific surface area of GO and its exceptional light absorption properties make it a promising candidate to improve the photocatalytic properties of $TiO_2$ nanotubes [12], for sensor fabrication [1]. However, the microstructure of GO is significantly different from that of graphene, with a high concentration of oxygen-containing functional groups, such as hydroxyl and epoxide groups, which impair its electronic properties [20]. Therefore, the reduction of GO to reduced graphene oxide (rGO) is essential to restore its excellent charge carrier mobility by decreasing the number of oxygen-containing functional groups [21]. In addition, rGO can enhance the photocatalytic activity of $TiO_2$ by improving charge transport, reducing electron-hole recombination, and increasing the adsorption of organic dyes and other pollutants on the surface [22]. To achieve GO reduction, agents like hydrazine and sodium borohydride have been widely reported as effective. However, due to their toxicity and environmental impact, there is a growing interest in exploring more sustainable and less toxic methods for GO reduction like thermal reduction [23]. Additionally, the GO nanosheets have polar nature (hydrophilic) and tends to aggregate when obtained rGO due to restored $\pi$ – $\pi$ interactions [24]. The resulting rGO exhibits low dispersion because it is hydrophobic, which can lead to agglomeration and negatively affect the material's conductivity [23]. Thus, controlling the dispersion of rGO when incorporated on the film is crucial to mitigate these issues.

This research focuses on the characterization of a material with potential application in photocatalysis. The material was obtained by incorporating thermally reduced graphene oxide into titanium dioxide by dip-coating deposition. The resulting samples were characterized by Raman spectroscopy, FEG-SEM, FTIR, TGA/DSC/DTG and UV-Vis spectroscopy.

## 2. **Experimental Procedures**

The experimental process is divided into three parts: step A, is composed by synthesizing the graphene oxide in solution. After that, the product is added to the $TiO_2$NTs on step B. The step C is composed by the thermal treatment of the product structure and step D details the obtention of $TiO_2$NTs/rGO. In Figure 1, are shown the steps of the process utilized for GO study reduction, on $TiO_2$NTs, under different values of thermal treatment temperatures.

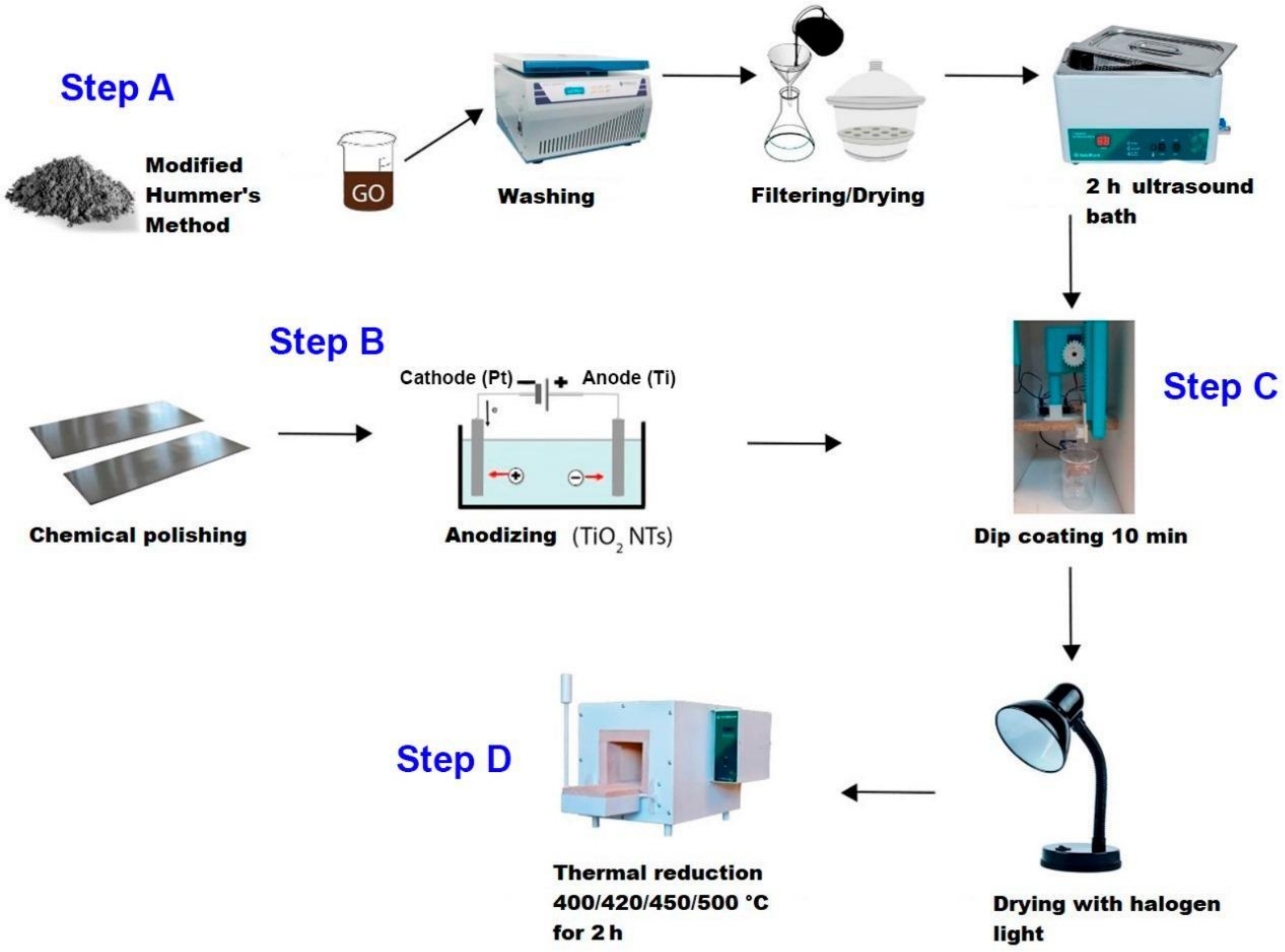

Figure 1. The steps A-D since the GO synthesis until obtaining the $TiO_2$NTs/rGO, using different temperatures of thermal treatment.

## Step A. GO Synthesis

GO was synthesized by the modified Hummers' method. A solution consisting of 3 g of Microflake HC 30 graphite (Nacional do Grafite – MG- Brazil), 69 mL of sulfuric acid ($H_2SO_4$), 1.5 g of sodium nitrate ($NaNO_3$), and 138 mL of deionized (DI) water were mixed through magnetic stirring at 40 °C for 5 min. The solution was cooled down to 5 °C, and then 9 g of potassium permanganate ($KMnO_4$) was added to the mixture; for being an exothermic reaction, at this step the temperature was controlled and stabilized at 40 °C for 30 min. Then, 138 mL of DI water was added, and the solution temperature was increased to 98 °C and then stabilized for 15 min. Afterward, 420 mL of DI water and 6 mL of hydrogen peroxide ($H_2O_2$) were added under magnetic stirring for 3 h. Finally, the samples were washed with a solution of DI water and hydrochloric acid (HCl) and centrifuged for 30 min at 4000 rpm, followed by a washing of just DI water, until the pH of the solution reached 5. After that, the samples were washed with ethyl alcohol, and were filtered for 24 h and let dry, as shown in figure 1.

## Step B. $TiO_2$ Nanotubes Synthesis

Titanium foils (with 1.00 cm × 1.50 cm × 0.5 mm) dimensions and 99 % purity, from Alfa Aesar) were prepared for the anodic oxidation by chemical polishing using nitric ($HNO_3$), acetic ($CH_3COOH$), and hydrofluoric acid (HF) solutions in a volume proportion of 3:1:1 for 2 min under stirring. Then, the samples were washed in DI water and dried with a nitrogen jet (figure 1).

For the anodic oxidation, the cathode used was platinum foils (Pt), and the prepared titanium foils were used as the anode. The foils were immersed in an electrochemical solution consisting of ethylene glycol ($C_2H_6O_2$) + 2.56 % (volume), deionized water, and 0.146 M of ammonium fluoride ($NH_4F$), under constant stirring at 22 °C. The anodization was carried out at a controlled temperature (22 °C) applying a constant voltage of 40 V for 30 min, obtaining amorphous $TiO_2$ nanotubes.

Lastly, after obtaining the amorphous $TiO_2$ nanotubes with the anodizing step, the samples were immersed in deionized water, acetone and isopropyl alcohol respectively to remove any residue from the electrolyte. The samples were then characterized using mainly the field emission gun scanning electron microscopy (FEG/SEM) to analyze the morphology of nanotubes formed.

## Step C. Synthesis of $TiO_2$NTs/GO Nanotubes Structure

To obtain the $TiO_2$NTs/GO structure, a dip-coating of the obtained samples of $TiO_2$NTs foil was carried out in the GO solution (compound by 618 mg of dried graphene oxide and 100 mL of DI water under a 2 h bath in ultrasonic sonication) for 10 minutes, each cycle of immersion having 40 s. Then, the sample was dried in halogen light (OSRAM 64543, 42 W) for 10 min, and the product obtained is the $TiO_2$NTs covered with a graphene oxide layer as shown in figure 1 and reported in a previous work from the research group [1].

## Step D. Synthesis of $TiO_2$NTs/rGO Structure

After the GO deposition, the structures were thermally treated for 2 h at 400, 420, 450 and 500 °C in a muffle furnace intending to obtain the titanium dioxide anatase phase and promoting the GO reduction, simultaneously. As a result, the $TiO_2$NTs covered with reduced oxide graphene were obtained (figure 1).

## 3. Samples Characterization

GO samples were characterized by Thermogravimetric analysis (TGA) by TGA55 Discovery, TA Instruments with a thermal rating of 10 °C per minute in an oxidative environment. $TiO_2$NTs/GO structure was characterized by Raman spectroscopy WITec, Confocal Raman Microscope Alpha300 R, green laser (532 nm), 45 mW. Samples morphologies were observed by Field emission scanning electron microscope (FEG/SEM; JMS6701F, Jeol, Japan) operated at an acceleration voltage of 1 kV. To obtain the optical Gap, UV-Vis spectroscopy was performed in the absorbance mode using a Thermo Scientific Evolution One Plus UV-Vis spectrophotometer with a wavelength range of 200-800 nm and step size of 1 nm in a 10 mm step length quartz cuvette as sample holder.

## 4. Results and Discussion

### 4.1. GO characterization

Thermogravimetric analysis (TGA) was used to investigate the thermal decomposition stages of the graphene oxide (GO) sample. In Figure 2, TGA, DTG, and DSC curves for the GO sample are presented. In the TGA curve, three distinct thermal events are identified: the first one with a mass loss observed between 25 °C and 100 °C, is attributed to the volatilization of water molecules adsorbed between the GO layers. The second event, occurring between 170 °C and 320 °C, shows a mass loss of approximately 30 % and is associated with the pyrolysis of oxygen-containing functional groups. Finally, the third event, resulting in about 50 % of mass loss, occurs between 545 °C and 645 °C, and is attributed to the combustion of the carbon skeleton of GO [25-26].

The DTG curve, highlighted in red in Figure 2, clearly illustrates these three thermal events with well-defined peaks, allowing the determination of the maximum decomposition temperatures ($T_{max}$) corresponding to each event. For the second and third events, the $T_{max}$ values are 209.6 °C and 604.9 °C, respectively. These values corroborate the expected ranges for the qualitative identification of graphene oxide samples, indicating the presence of $sp^2/sp^3$ hybridized carbon and providing an estimate of the disorder level and the presence of oxygenated functional groups [26].

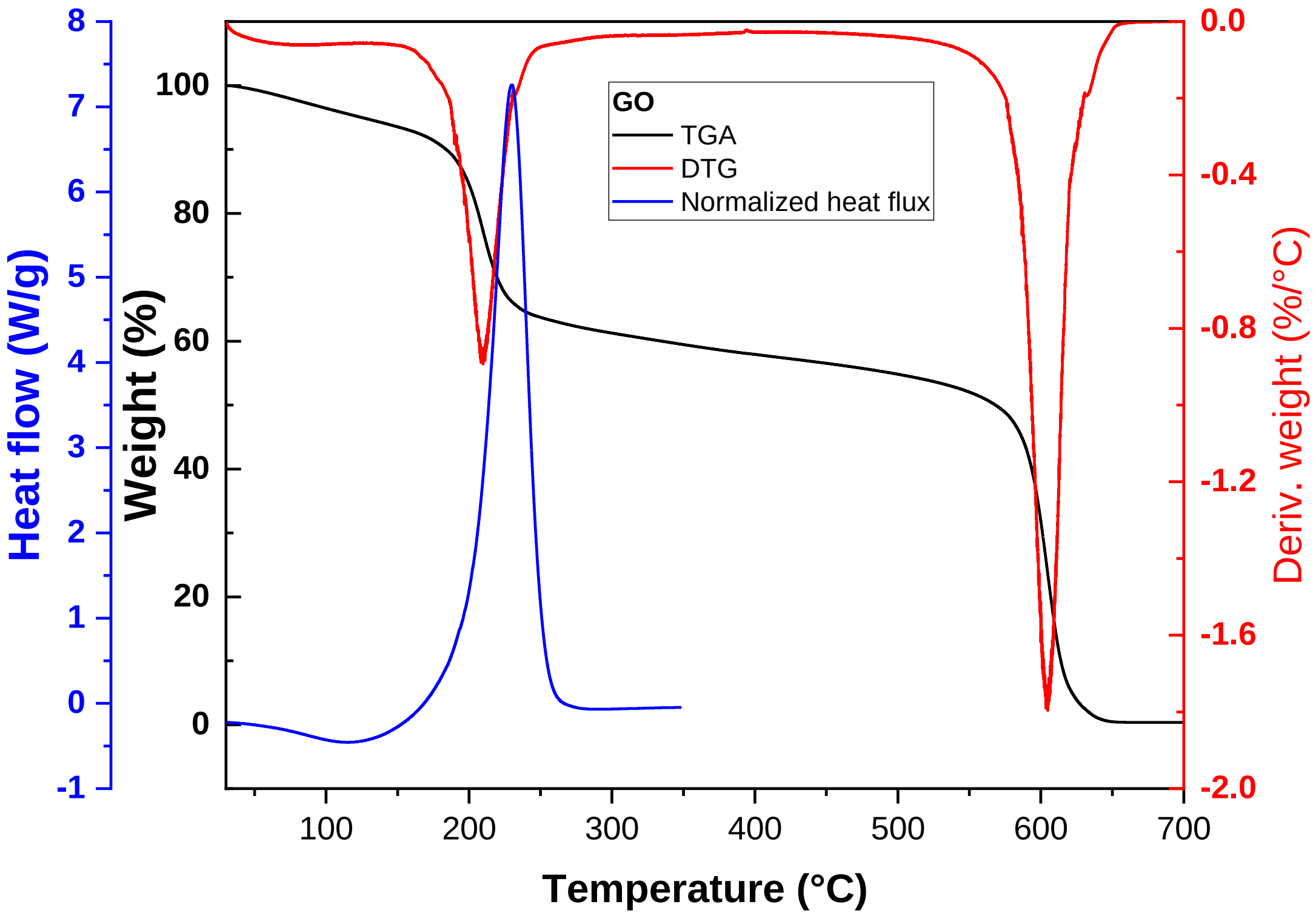

**Figure 2. TGA (in black), DTG (in red) and DSC (in blue) curves of GO.**

In the DSC curve of the graphene oxide sample, a discrete endothermic peak, attributed to the volatilization of adsorbed water, and an intense exothermic peak near 230 °C are observed, likely due to the removal and decomposition of oxygen-containing functional groups. This analysis not only defines the operating and thermal treatment limits of the graphene oxide samples but also indicates the quality of the synthesized graphene oxide.

In Figure 3 a,b) the FEG-SEM images of $TiO_2$NTs are shown. It can be observed that the nanotubes present a diameter of approximately 57 nm and 1750 nm of length. In Figure 4, the FEG-SEM images of $TiO_2$NTs/rGO systems obtained with a) 400 °C, b) 420 °C, c) 450 °C and d) 500 °C are presented, and it is possible to observe that for the first three temperatures, there is a high dispersion of GO over the nanotubes, which is not observed for the sample obtained at 500 °C. One hypothesis is that at 500 °C, the degradation of the film begins according to what is observed in the TGA results. Furthermore, up to a temperature of 420 °C, a reduction in nanotube diameter was observed due to the high temperature, the diameter increases at 450 °C and 500 °C.

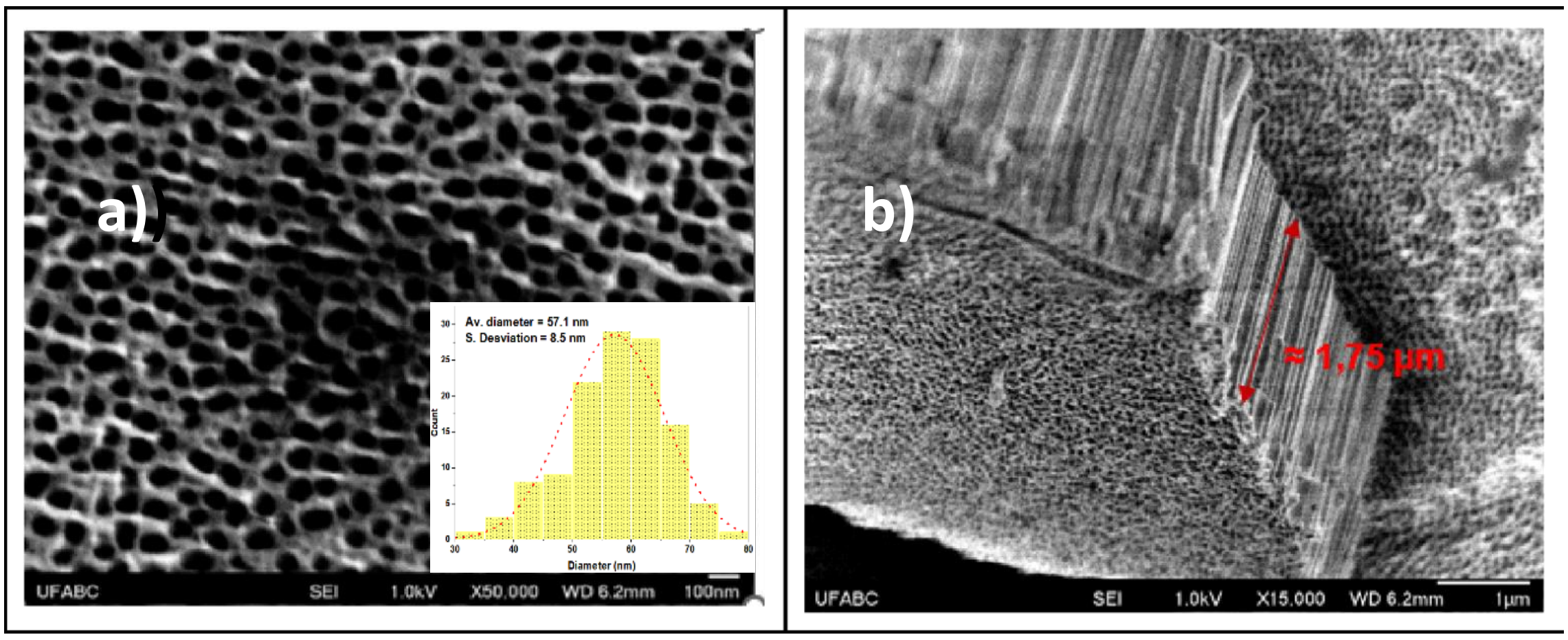

**Figure 3. FEG-SEM images of (a) top and (b) lateral of $TiO_2$NTs.**

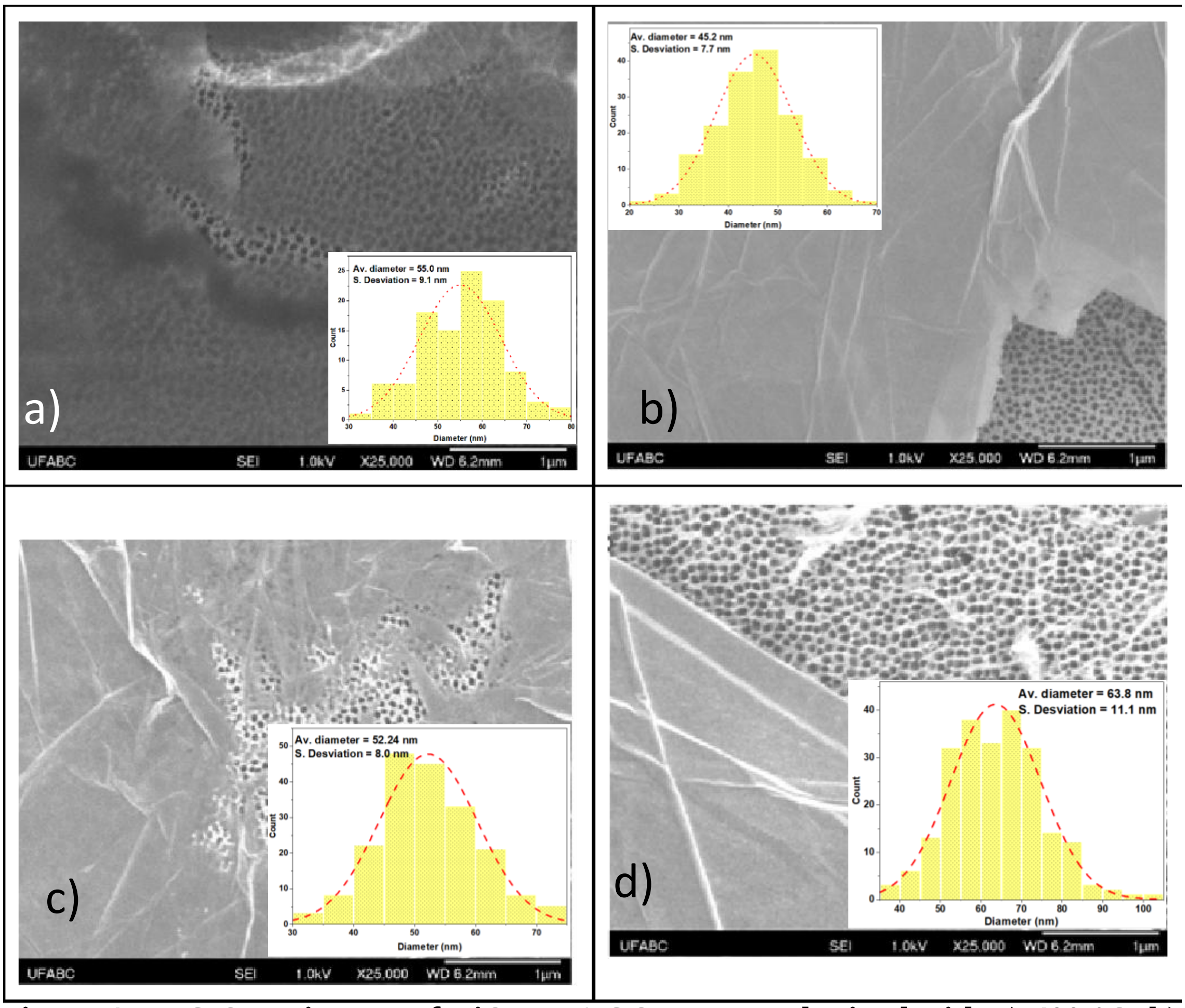

**Figure 4. FEG-SEM images of $TiO_2$NTs/rGO systems obtained with a) 400 °C, b) 420 °C, c) 450 °C and d) 500 °C**

In Figure 5, the Raman spectra of samples obtained are presented. In Figure 5a, we observed the presence of characteristic vibrational modes $E_g$ at 144 $cm^{-1}$, $B_{1g}$ at 389 $cm^{-1}$, $A_{1g}+B_{1g}$ at 519 $cm^{-1}$, and $E_g$ at 644 $cm^{-1}$, of anatase phase of $TiO_2$ with thermal treatment [27]. The samples that were not subjected to thermal treatment did not show any clear characteristic spectral bands, such as those observed, except for two large bumps, which indicate the $TiO_2$ amorphous state. One broad bulge at approximately 197 $cm^{-1}$ is assigned to the $E_g$ mode corresponding to the anatase phase. The other bulge is in the region of ~ 614 $cm^{-1}$, which belongs to the $A_{1g}$ mode corresponding to the rutile phase. The fact that these two broad bumps extend over the wavenumber zones covering some typical vibrational peaks of the anatase and rutile phases in the very sensitive Raman spectra demonstrates that $TiO_2$ has suffered a phase change. It is possible to observe the presence of this band in samples obtained with a thermal treatment above 400 °C. Figure 5b shows the Raman spectra of the graphene oxide, $TiO_2$NTs/GO and the $TiO_2$NTs/rGO nanocomposite. Raman spectra were deconvoluted using Lorentzian curves, which consist of the first order Raman modes (D, D", D' and G). The D band, located around ~1352 $cm^{-1}$, is due to $sp^3$ defects, while the G band, at ~1600 $cm^{-1}$, is attributed to in-plane vibrations in the graphene lattice of $sp^2$ carbon atoms and a doubly degenerate $E_{2g}$ phonon mode at the center of the Brillouin zone. The D" band at 1500-1570 $cm^{-1}$ is related to the amorphous phase and its intensity is inversely related to the crystallinity. The D' band at ~1620 $cm^{-1}$ corresponds to an intravalley resonance with the G band and undergoes splitting due to impurities [28].

Deconvolution was also used to determine the presence of the D* band, characteristic of the presence of $sp^3$ hybridizations (Figure 5b). It can be observed the effect of temperature on GO expressed in the half width (FWHM) of the G band (Table 1), where an increase at a temperature of 400 °C and then a decrease can be attributed to the effective reduction of GO, hence the sample shows an improvement of the crystalline quality~~,~~ and a decrease of structural defects. Here, it is also observed the behavior of the $I_D/I_G$ as a function of thermal reduction in the $TiO_2$NTs/rGO. This parameter provides a measure of the degree of disorder and crystalline size of graphitic materials. It is possible to notice a reduction in the $I_D/I_G$ ratio with increasing temperature up to 420 °C indicating the change in $sp^3$ to $sp^2$ hybridization, which may be associated with the reduction of GO. For the samples obtained with thermal treatment of 450 and 500 °C an increase in $sp^2/sp^3$ ratio is observed due to the decrease in the functional groups. This may be due to the combustion of the carbon matrix that occurs near this temperature according to the TGA results (Fig. 2).

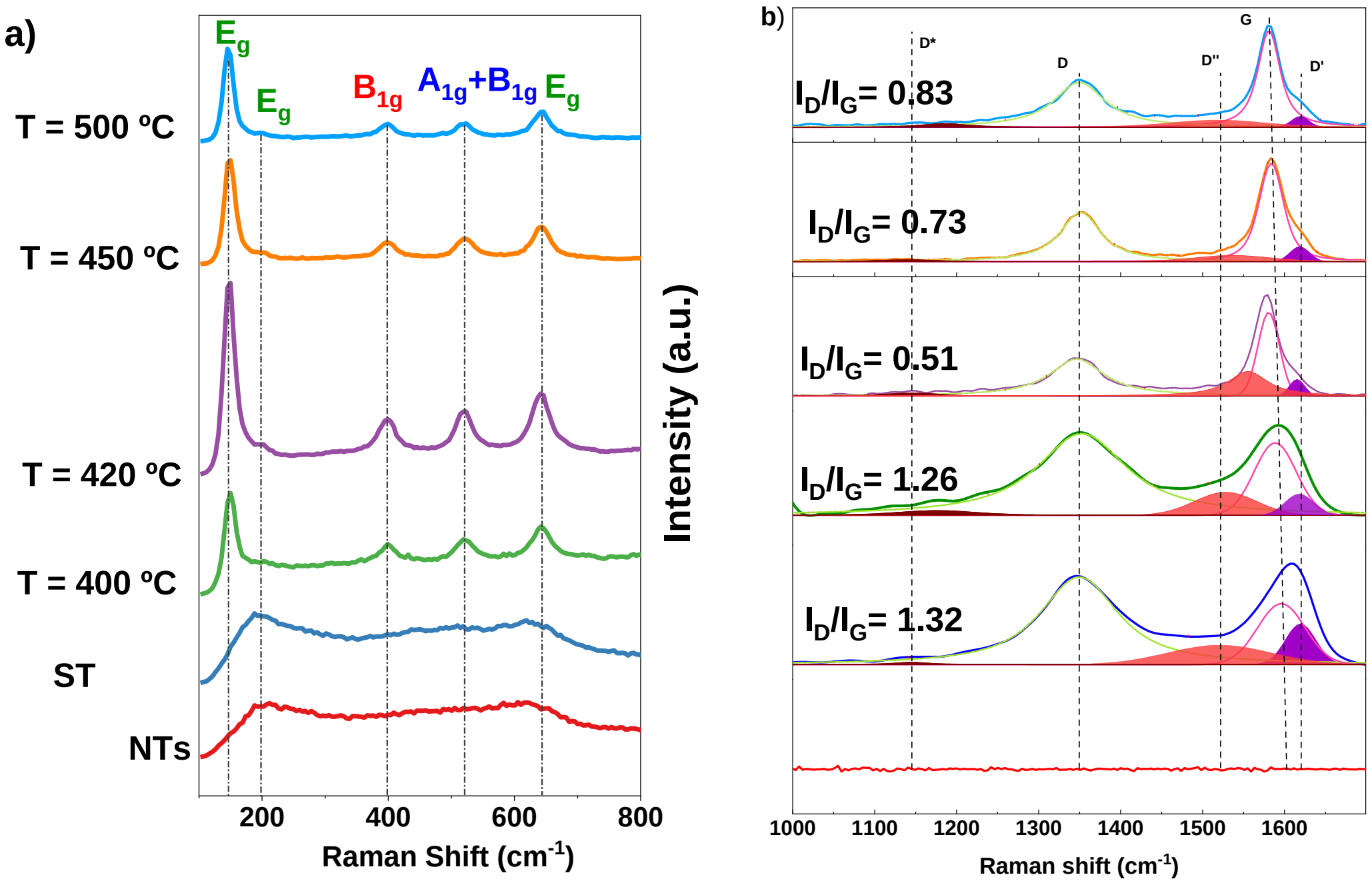

**Figure 5. Raman spectroscopy of $TiO_2$NTs/rGO thermally treated for 2 h under different temperatures a) Raman spectra of the characteristic typical bands of $TiO_2$. b) Raman spectra of the characteristic typical bands of GO and rGO.**

Figure 6 shows the characteristic bands of the 2D region of graphitic materials, due to the second order dispersion of phonons (two phonons of the Brillouin zone). The position of the bands was determined using the Lorentzian function. There is the G' band at ~2690 $cm^{-1}$, D+D' at ~2920 $cm^{-1}$ and a D+D'' band at ~ 2440 $cm^{-1}$. Here, we observed a shift position of the G' band, which indicates that when the material is exposed to higher temperature, it undergoes a reduction of the functional groups. On the other hand, the decrease of the D+D' band indicates that up to a temperature of 420 °C, the material experienced a decrease of its defects in the crystal lattice, such as dopants and vacancies. As the temperature increases, the formation of these types of defects is observed and the crystalline quality of the material decreases. The temperature increase causes the appearance of the D+D'' band, which is directly associated with stacking and edge defects in the graphitic material [29-31]. As can be seen in the position of the bands (Table 1) and in the shapes of the Raman spectra (Figure 5 - 6), the increase in temperature generates an exfoliation, corroborating the publications of exfoliation at low temperatures (< 500 °C), which are attributed to the pressure generated by the elimination of the functional groups: C-OH, C-O, C=O and COOH in the form of gases overcoming the Van de Waals forces that bind the GO layers [32,33].

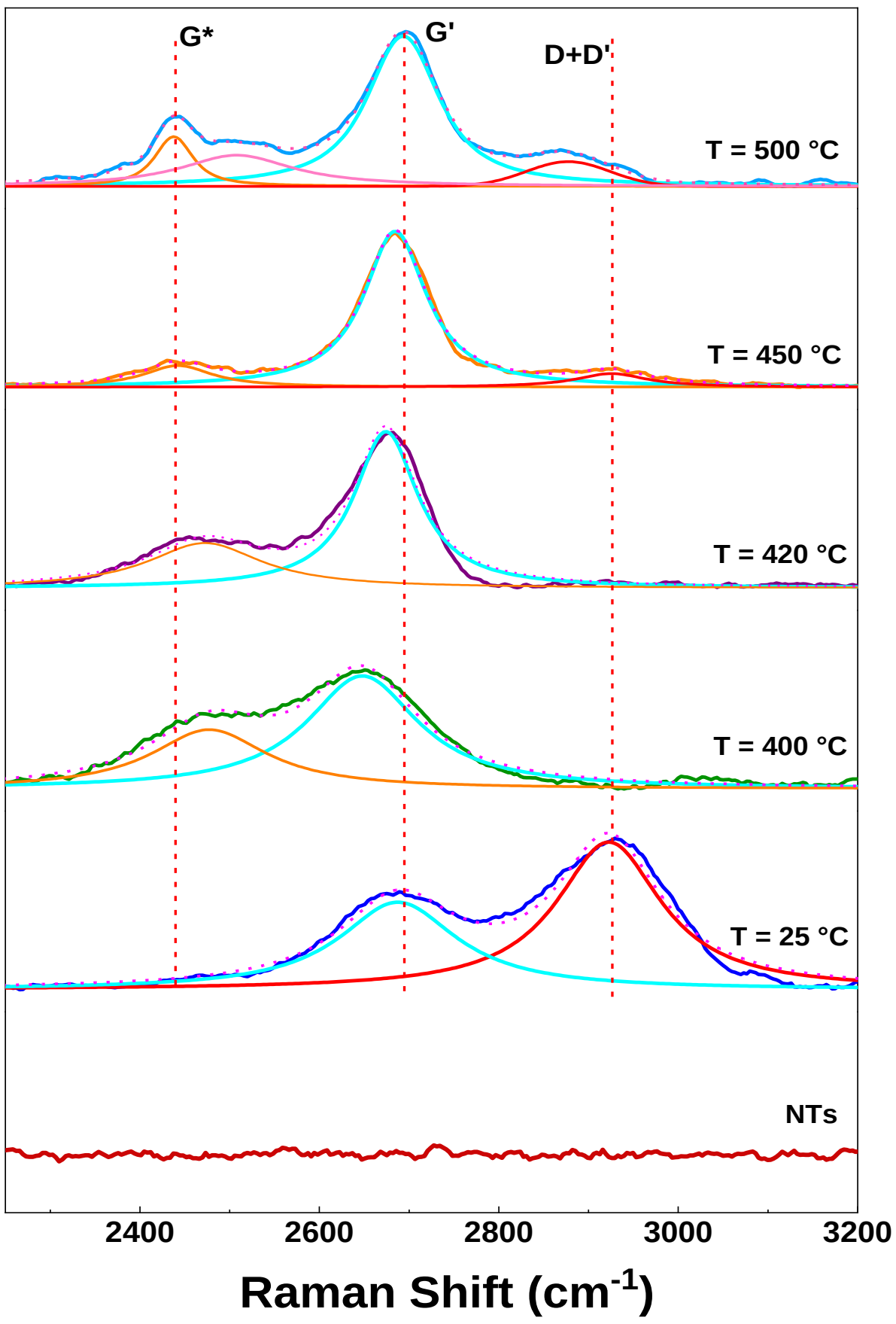

**Figure 6. Raman spectroscopy of $TiO_2$NTs/GO thermally treated for 2h under different temperatures for the 2D band.**

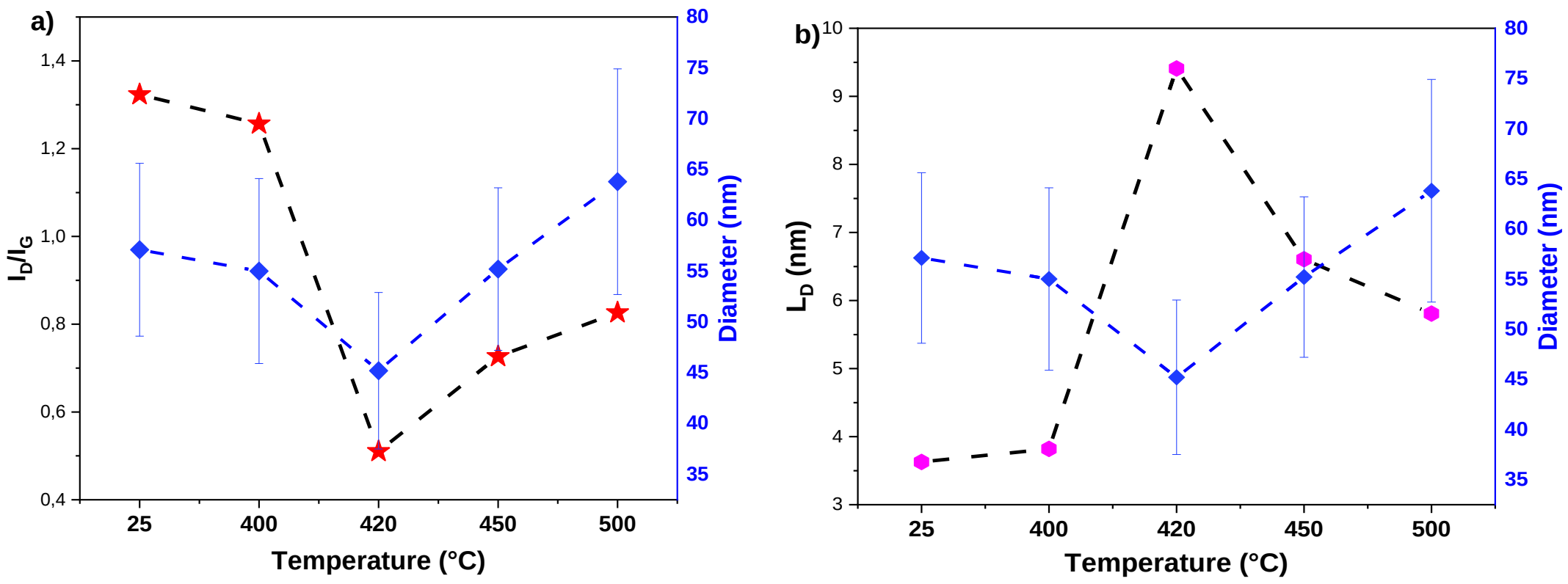

**Figure 7. a) $I_D/I_G$ ratio and diameter of $TiO_2$NTs/GO and b) $L_D$ and diameter of $TiO_2$NTs/rGO with thermal treatment temperature (T= 400, 420, 450 and 500 °C)**

In Figure 7a, the GO undergoes a structural and morphological change, as well as the $TiO_2$NTs, evidenced in its diameter. On the other hand, the increase in mean distance between defects ($L_D$), calculated using the Tuinstra-Koenig model formulas [34], as shown in figure 7b can be observed the reduction of defects in the $TiO_2$NTs/rGO, which is associated with temperature. Summarizing, an initial reduction of GO can be evidenced at 400 ºC, a further reduction and stabilization at 420 ºC, a reformation process of functional groups or formation of edge defects at 450 ºC and finally a further reduction at 500 ºC. It can be concluded that the optimum temperature for the reduction is 420 °C. These results indicate that the change in electrical properties is due to the reduction of oxygen functional groups.

| Sample | Band position ($cm^{-1}$) | | | | | | | |
| --- | --- | --- | --- | --- | --- | --- | --- | --- |
| | **D** | **G** | **D'** | **D''** | **D*** | **D+D''** | **G'** | **D+D'** |
| **T = 25°C** | 1349.36 | 1596.07 | 1619.56 | 1520.69 | 1145.80 | - | 2692.36 | 2924.60 |
| **T = 400°C** | 1352.60 | 1596.07 | 1620.17 | 1521.35 | 1175.51 | 2469.92 | 2650.22 | - |
| **T = 420°C** | 1346.45 | 1580.60 | 1615.15 | 1555.45 | 1144.94 | 2496.19 | 2676.98 | - |
| **T = 450°C** | 1351.02 | 1583.76 | 1618.41 | 1536.58 | 1139.52 | 2446.20 | 2684.54 | 2920.27 |
| **T = 500°C** | 1349.67 | 1581.03 | 1618.95 | 1518.37 | 1185.83 | 2455.93 | 2692.41 | 2878.75 |

**Table 1. Position of the bands identified in the Raman spectra of the samples without thermal treatment and with thermal treatment at 400, 420, 450 and 500 °C.**

Considering the D* positions obtained in this research (Table 1) and comparing with the works by [28] an anomalous behavior of the position related the thermal treatment can be evidenced. Considering that this research analyzes a nanostructured material, the anomalous behavior could be due to the absorption of $CO_2$ observed in the FTIR spectra, that may occur due to the interaction of the hydroxyl groups of the GO surface with $CO_2$ molecules, showing that GO can be a promising material for the capture of $CO_2$ from the air [35].

The FTIR band centered at 3299 $cm^{-1}$ of $TiO_2$NTs/rGO (Figure 8), corresponds to hydroxyl group (O-H) stretching vibrations, which are observed from 2350 to 3740 $cm^{-1}$. In addition, C-H bands from aromatic stretching centered at 2935 $cm^{-1}$, C=O (carbonyl group) stretching centered at 1722 $cm^{-1}$, aromatic C=C of non-oxidized $sp^2$ bonds at 1626-1632 $cm^{-1}$, C-OH at 1284 $cm^{-1}$ and C-O group band at 1225 $cm^{-1}$ were also identified. Also, the bands appearing around 2796 -3745 $cm^{-1}$ correspond to stretching vibrations of OH groups attached to titanium atoms (Ti-OH) [36], confirming an interaction between GO and $TiO_2$. Due to the increase in temperature, variations in the relative percentage of functional groups were found. The most evident decrease was observed in the -OH band decreasing by ~ 25 p.p. due to a reduction of GO to rGO [37].

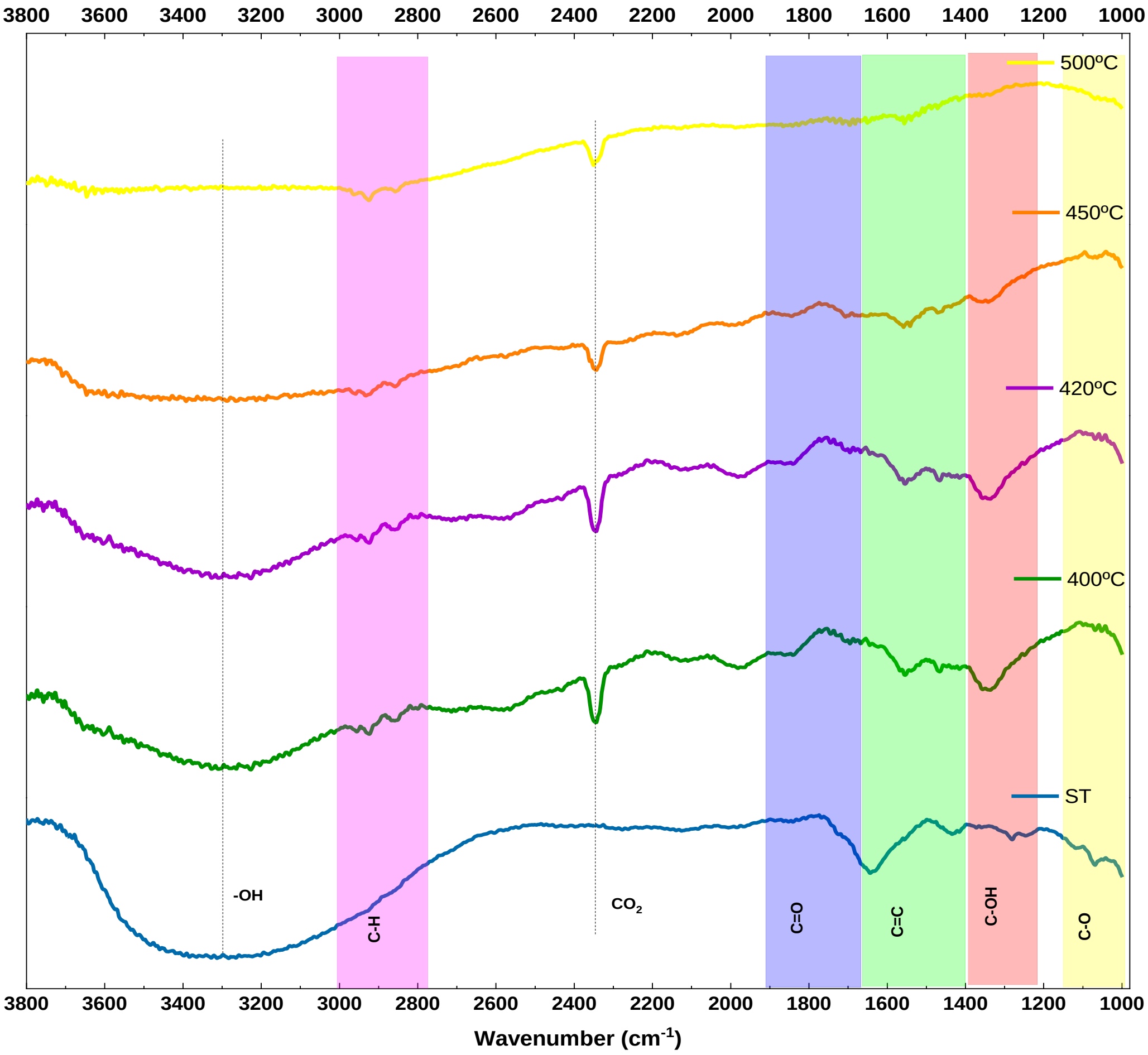

**Figure 8. FTIR spectrums to the $TiO_2$NTs/rGO as a function of the temperatures.**

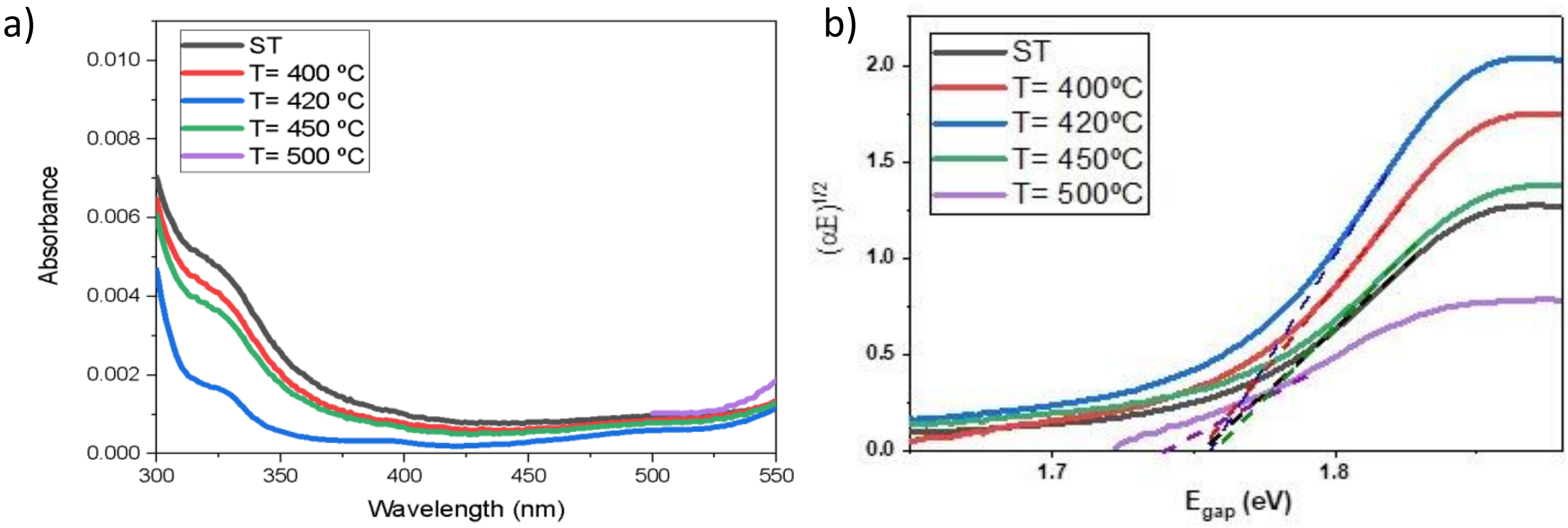

**Figure 9 a) The Uv-vis spectral and b) the optical band gap ($E_{gap}$) values at different thermal treatment temperatures of $TiO_2$NTs/rGO structures.**

Figure 9 a) shows the UV-Vis spectrum of the $TiO_2$NTs/rGO structures, in which is clearly observed the decrease of the absorbance to the thermal treatment 420 ºC due to reduction of the functional groups OH and oxygen [38] which confirmed the Raman results. The optical band gap energy of the sample can be obtained by applying Tauc's formula $(\alpha h v)^{(1/2)}=A(hv-E_v)$ [39] from the Uv-vis spectrums, where $\alpha$ is the absorption coefficient, h is Planck's constant, $\nu$ is the frequency, A is a constant of proportionality, $E_v$ is the optical band gap and n is Tauc's exponent. For our analysis, the Tauc exponent used was½, i.e. for direct transitions allowed. On the other hand, extrapolation of the Tauc curve along the straight-line portion to the x-intercept at $y = 0$ reveals the energy of the optical band gap. The Tauc relation applies for photon energies ($h\nu$) higher than the band gap energy ($E_{gap}$) as significant absorption occurs only above this threshold [40]. The band gap commonly reported for GO is ~3.5 eV [41,42]. Similarly, the band gap by Tauc Plot for $TiO_2$ nanoparticles and nanotubes is around 3 eV [43,44]. When nanoparticles such as Au are added to $TiO_2$NTs, a band gap of less than 3 eV is achieved [45]. In the case of $TiO_2$NTs/GO nanocomposites, the mixture also helps to obtain a band gap less than 3 eV [46]. Therefore, the band gap values obtained are 1.7 -1.8 eV which the heat treatment process could help to reach these values.

## Conclusion

This study had rigorously examined the thermal reduction of graphene oxide (GO) within titanium dioxide nanotubes ($TiO_2$NTs), providing critical insights into the optimization of these nanocomposites for advanced applications. The identification of 420 °C as the optimal reduction temperature marks a pivotal finding, as it balances the reduction of oxygen-containing functional groups with the preservation of structural integrity, thereby enhancing the material's electrical conductivity and overall its performance. The characterization results, including Raman spectroscopy, FTIR, and TGA, robustly demonstrate the successful integration and reduction of GO into the $TiO_2$ matrix, yielding reduced graphene oxide (rGO) with improved crystallinity up to the temperature. Beyond this point, the emergence of new defects suggests a delicate interplay between thermal treatment and material quality, which must be carefully explored in future applications such as $CO_2$ storage devices. Furthermore, the significant decrease in hydroxyl groups and the corresponding reduction in band gap energy underscore the potential of these nanocomposites in photocatalysis and sensor technology, where electronic and optical properties are paramount. The transition of rGO towards semi-metallic or semiconductor behavior with increased thermal treatment opens new avenues for the fine-tuning of these materials for specific functionalities.

In conclusion, the findings of this research underscore the crucial role of thermal processing in tailoring the physicochemical properties of $TiO_2$NTs/GO composites. This work not only advances our understanding of the thermal behavior of GO in such systems but also lays the groundwork for future studies aimed at optimizing these materials for a broad spectrum of technological applications.

## Acknowledgment

We thank Central Multiusuária - SA from UFABC for the equipment used in the characterization of our samples, Financiadora de Estudos e Projetos [grant numbers FINEP 01.13.0371.00, 01.11.0135.00] and Microelectronic Laboratory from Polytechnic School of USP for the Raman measurements. A. Champi would like to thank for the financial support to “National Council for Scientific and Technological Development – CNPq”. Process: 408397/2022–5, FAPESP Grant (2022/11894-1) and CNPq process: 302584/2023-4.

## Funding Declaration:

The authors received support from CNPq and FAPESP for the submitted work.

## References

[1] K.F. Albertin, L. Akashi, R. Challhua, J. Zúñiga, M. Rivera, W. Rondan, T.A. Cortiz, S. Longobardi, L. Barreto, A. Champi, Low-cost synthesis of titanium dioxide nanotubes/reduced graphene oxide heterostructure for pH sensor applications. Diamond Relat. Mater. 137, 110086 (2023). https://doi.org/10.1016/J.DIAMOND.2023.110086.

[2] S.J. Armaković, M.M. Savanović, S. Armaković, Titanium Dioxide as the Most Used Photocatalyst for Water Purification: An Overview. Catalysts 13(1), 26 (2022). https://doi.org/10.3390/catal13010026.

[3] C.B. Anucha, I. Altin, E. Bacaksiz, V.N. Stathopoulos, Titanium dioxide ($TiO_2$)-based photocatalyst materials activity enhancement for contaminants of emerging concern (CECs) degradation: In the light of modification strategies. Chem. Eng. J. Adv. 10, 100262 (2022). https://doi.org/10.1016/j.ceja.2022.100262.

[4] R.R. Ikreedeegh, Md.A. Hossen, M. Tahir, A.A. Aziz, A comprehensive review on anodic TiO2 nanotube arrays (TNTAs) and their composite photocatalysts for environmental and energy applications: Fundamentals, recent advances and applications. Coord. Chem. Rev. 499, 215495 (2024). https://doi.org/10.1016/j.ccr.2023.215495.

[5] T.M. Serikov, A.S. Kayumova, A.S. Baltabekov, L.F. Ilyina, P.A. Zhanbirbayeva, Photocatalytic Activity of Nanocomposites Based on Titania Nanorods and Nanotubes Doped with Ag and Reduced Graphene Oxide Nanoparticles. Nanobiotechnol. Rep. 18(2), 207–215 (2023). https://doi.org/10.1134/s2635167623700040.

[6] M. Kulkarni, A. Mazare, P. Schmuki, A. Iglic, Influence Of Anodization Parameters on Morphology Of TiO2 Nanostructured Surfaces. Adv. Mater. Lett. 7(1), 23–28 (2016). https://doi.org/10.5185/AMLETT.2016.6156.

[7] E. Isik, L.B. Tasyurek, I. Isik, N. Kilinc, Synthesis and analysis of TiO2 nanotubes by electrochemical anodization and machine learning method for hydrogen sensors. Microelectron. Eng. 262, 111834 (2022). https://doi.org/10.1016/j.mee.2022.111834.

[8] K. Alkanad, A. Hezam, N. Al-Zaqri, M.A. Bajiri, G. Alnaggar, Q.A. Drmosh, H.A. Almukhlifi, L. Neratur Krishnappagowda, One-Step Hydrothermal Synthesis of Anatase TiO2 Nanotubes for Efficient Photocatalytic CO2 Reduction. ACS Omega 7(43), 38686–38699 (2022). https://doi.org/10.1021/acsomega.2c04211.

[9] A.F. Cipriano, C. Miller, H. Liu, Anodic growth and biomedical applications of TiO2 nanotubes. J. Biomed. Nanotechnol. 10(10), 2977–3003 (2014). https://doi.org/10.1166/JBN.2014.1927.

[10] V. Binas, D. Venieri, D. Kotzias, G. Kiriakidis, Modified TiO2 based photocatalysts for improved air and health quality. J. Materiomics 3(1), 3–16 (2017). https://doi.org/10.1016/J.JMAT.2016.11.002.

[11] B. Pant, M. Park, S.J. Park, Recent Advances in TiO2 Films Prepared by Sol-Gel Methods for Photocatalytic Degradation of Organic Pollutants and Antibacterial Activities. Coatings 9(10), 613 (2019). https://doi.org/10.3390/COATINGS9100613.

[12] J. Moma, J. Baloyi, Modified Titanium Dioxide for Photocatalytic Applications. Photocatalysts - Applications and Attributes. https://doi.org/10.5772/intechopen.79374.

[13] A. Zhumabekov, T. Dossanov, A. Kassanova, N. Ispulov, A. Iskakova, D. Temirbayeva, Z. Daniyarova, Enhancement of optoelectronic performance by plasmonic effect in TiO2-rGO/Ag-TiO2 based on UV detectors. Physica Scripta 100(2), 025935 (2025). https://doi.org/10.1088/1402-4896/adab3e.

[14] X. Kang, S. Liu, Z. Dai, Y. He, X. Song, Z. Tan, Titanium dioxide: From engineering to applications. Catalysts 9(2) (2019). https://doi.org/10.3390/catal9020191.

[15] W. Xie, R. Li, Q. Xu, Enhanced photocatalytic activity of Se-doped TiO2 under visible light irradiation. Sci. Rep. 8(1), 1–10 (2018). https://doi.org/10.1038/s41598-018-27135-4.

[16] A. Aljaafari, Effect of Metal and Non-metal Doping on the Photocatalytic Performance of Titanium dioxide (TiO2): A Review. Curr. Nanosci. 18(4), 499–519 (2021). https://doi.org/10.2174/1573413717666210706115018.

[17] P.S. Basavarajappa, S.B. Patil, N. Ganganagappa, K.R. Reddy, A.V. Raghu, C.V. Reddy, Recent progress in metal-doped TiO2, non-metal doped/codoped TiO2 and TiO2 nanostructured hybrids for enhanced photocatalysis. Int. J. Hydrog. Energy 45(13), 7764–7778 (2020). https://doi.org/10.1016/J.IJHYDENE.2019.07.241.

[18] J. Chen, F. Qiu, W. Xu, S. Cao, H. Zhu, Recent progress in enhancing photocatalytic efficiency of TiO2-based materials. Appl. Catal. A Gen. 495, 131–140 (2015). https://doi.org/10.1016/J.APCATA.2015.02.013.

[19] M. Humayun, F. Raziq, A. Khan, W. Luo, Modification strategies of TiO2 for potential applications in photocatalysis: A critical review. Green Chem. Lett. Rev. 11(2), 86–102 (2018). https://doi.org/10.1080/17518253.2018.1440324.

[20] F. Li, X. Jiang, J. Zhao, S. Zhang, Graphene oxide: A promising nanomaterial for energy and environmental applications. Nano Energy 16, 488–515 (2015). https://doi.org/10.1016/J.NANOEN.2015.07.014.

[21] F. Khan, M.S. Khan, S. Kamal, M. Arshad, S.I. Ahmad, S.A.A. Nami, Recent advances in graphene oxide and reduced graphene oxide based nanocomposites for the photodegradation of dyes. J. Mater. Chem. C 8(45), 15940–15955 (2020). https://doi.org/10.1039/d0tc03684f.

[22] L. Wei, S. Chen, Y. Yang, Y. Dong, W. Song, R. Fan, Reduced graphene oxide modified TiO2 semiconductor materials for dye-sensitized solar cells. RSC Adv. 6(103), 100866–100875 (2016). https://doi.org/10.1039/c6ra22112b.

[23] P. Zhang, Z. Li, S. Zhang, G. Shao, Recent Advances in Effective Reduction of Graphene Oxide for Highly Improved Performance Toward Electrochemical Energy Storage. Energy Environ. Mater. 1(1), 5–12 (2018). https://doi.org/10.1002/eem2.12001.

[24] M. Palomba, G. Carotenuto, A. Longo, A Brief Review: The Use of L-Ascorbic Acid as a Green Reducing Agent of Graphene Oxide. Mater. 15(18) (2022). https://doi.org/10.3390/ma15186456.

[25] A. Morais, J.P.C. Alves, F.A.S. Lima, M. Lira-Cantu, A.F. Nogueira, Enhanced photovoltaic performance of inverted hybrid bulk-heterojunction solar cells using TiO2/reduced graphene oxide films as electron transport layers. J. Photonics Energy 5(1), 057408 (2015). https://doi.org/10.1117/1.jpe.5.057408.

[26] F. Farivar, P.L. Yap, K. Hassan, T.T. Tung, D.N. Tran, A.J. Pollard, D. Losic, Unlocking thermogravimetric analysis (TGA) in the fight against “Fake graphene” materials. Carbon 179, 505–513 (2021).

[27] A.E.F. Oliveira, G.B. Braga, C.R.T. Tarley, Thermally reduced graphene oxide: synthesis, studies and characterization. J. Mater. Sci. 53, 12005–12015 (2018). https://doi.org/10.1007/s10853-018-2473-3.

[28] A.Y. Lee, K. Yang, N.D. Anh, C. Park, S.M. Lee, T.G. Lee, M.S. Jeong, Raman study of D* band in graphene oxide and its correlation with reduction. Appl. Surf. Sci. 536, 147990 (2021). https://doi.org/10.1016/j.apsusc.2020.147990.

[29] S.L.L.M. Ramos, M.A. Pimenta, A. Champi, Multiple-excitation study of the double-resonance Raman bands in rhombohedral graphite. Carbon 179, 683–691 (2021). https://doi.org/10.1016/j.carbon.2021.01.154.

[30] T.A. Nguyen, J.-U. Lee, D. Yoon, H. Cheong, Excitation Energy Dependent Raman Signatures of ABA- and ABC-stacked Few-layer Graphene. Sci. Rep. 4(1) (2014). https://doi.org/10.1038/srep04630.

[31] D.L. Mafra, G. Samsonidze, L.M. Malard, D.C. Elias, J.C. Brant, F. Plentz, E.S. Alves, M.A. Pimenta, Determination of LA and TO phonon dispersion relations of graphene near the Dirac point by double resonance Raman scattering. Phys. Rev. B 76(23) (2007). https://doi.org/10.1103/physrevb.76.233407.

[32] C. Zhang, W. Lv, X. Xie, D. Tang, C. Liu, Q.-H. Yang, Towards low temperature thermal exfoliation of graphite oxide for graphene production. Carbon 62, 11–24 (2013). https://doi.org/10.1016/j.carbon.2013.05.033.

[33] T.D. Dao, H.M. Jeong, Graphene prepared by thermal reduction–exfoliation of graphite oxide: Effect of raw graphite particle size on the properties of graphite oxide and graphene. Mater. Res. Bull. 70, 651–657 (2015).

https://doi.org/10.1016/j.materresbull.2015.05.038.

[34] P. Mallet-Ladeira, P. Puech, C. Toulouse, M. Cazayous, N. Ratel-Ramond, P. Weisbecker, G.L. Vignoles, M. Monthioux, A Raman study to obtain crystallite size of carbon materials: A better alternative to the Tuinstra–Koenig law. Carbon 80, 629–639 (2014). https://doi.org/10.1016/j.carbon.2014.09.006.

[35] B.E. Arango Hoyos, H.F. Osorio, E.K. Valencia Gómez, Exploring the capture and desorption of CO2 on graphene oxide foams supported by computational calculations. Sci. Rep. 13, 14476 (2023). https://doi.org/10.1038/s41598-023-416834.

[36] G. Habibi Jetani, M.B. Rahmani, TiO2/GO nanocomposites: synthesis, characterization, and DSSC application. Eur. Phys. J. Plus 135, 720 (2020). https://doi.org/10.1140/epjp/s13360-020-00739-4.

[37] Abid, P. Sehrawat, S.S. Islam, P. Mishra, S. Ahmad, Reduced graphene oxide (rGO) based wideband optical sensor and the role of Temperature, Defect States and Quantum Efficiency. Sci. Rep. 8(1), 3537 (2018). https://doi.org/10.1038/s41598-018-21686-2.

[38] T.F. Emiru, D.W. Ayele, Controlled synthesis, characterization and reduction of graphene oxide: A convenient method for large scale production. Egypt. J. Basic Appl. Sci. 4(1), 74–79 (2017). https://doi.org/10.1016/j.ejbas.2016.11.002.

[39] K. Thambiratnam, S.A. Reduan, Z.C. Tiu, H. Ahmad, Application of two-dimensional materials in fiber laser systems. Nano Optics 227–264 (2020). https://doi.org/10.1016/B978-0-12-818392-2.00009-3.

[40] J. Tauc, Optical properties of non-crystalline solids. Optical Properties of Solids, 277–313 (1972).

[41] T. Tene, M. Guevara, F. Benalcázar Palacios, T.P. Morocho Barrionuevo, C. Vacacela Gomez, S. Bellucci, Optical properties of graphene oxide. Front. Chem. 11 (2023). https://doi.org/10.3389/fchem.2023.1214072.

[42] H.-C. Hsu, I. Shown, H.-Y. Wei, Y.-C. Chang, H.-Y. Du, Y.-G. Lin, C.-A. Tseng, C.-H. Wang, L.-C. Chen, Y.-C. Lin, K.-H. Chen, Graphene oxide as a promising photocatalyst for CO2 to methanol conversion. Nanoscale 5(1), 262–268 (2013). https://doi.org/10.1039/c2nr31718d.

[43] G. Nabi, W. Raza, M.B. Tahir, Green Synthesis of TiO2 Nanoparticle Using Cinnamon Powder Extract and the Study of Optical Properties. J. Inorg. Organomet. Polym. Mater. 30(4), 1425–1429 (2019). https://doi.org/10.1007/s10904-019-01248-3.

[44] M. Méndez-Galván, C.A. Celaya, O.A. Jaramillo-Quintero, J. Muñiz, G. Díaz, H.A. Lara-García, Tuning the band gap of M-doped titanate nanotubes (M = Fe, Co, Ni, and Cu): an experimental and theoretical study. Nanoscale Adv. 3(5), 1382–1391 (2021). https://doi.org/10.1039/d0na00932f.

[45] S.K. Khore, S.R. Kadam, S.D. Naik, B.B. Kale, R.S. Sonawane, Solar light active plasmonic Au@TiO2 nanocomposite with superior photocatalytic performance for H2 production and pollutant degradation. New J. Chem. 42(13), 10958–10968 (2018). https://doi.org/10.1039/c8nj01410h.

[46] Rajoria, M. Vashishtha, V.K. Sangal, Electrochemical treatment of electroplating wastewater using synthesized GO/TiO2 nanotube electrode. Environ. Sci. Pollut. Res. 30(27), 71226–71251 (2023). https://doi.org/10.1007/s11356-023-27366-7.